\documentclass[12pt]{spieman}  
\usepackage{amsmath,amsfonts,amssymb}
\usepackage{graphicx}
\usepackage{setspace}
\usepackage{tocloft}
\usepackage{lineno}
\DeclareUnicodeCharacter{02BB}{\textquoteleft}

\title{Persistence in Linear-mode Avalanche Photodiodes}

\author[a,b,*]{Guillaume Huber}
\author[b]{Michael Bottom}
\author[c]{Shane Jacobson}
\author[d]{Ian Baker}
\author[d]{Dan Owton}
\author[d]{Matthew Hicks}
\author[d]{Chris Maxey}
\author[d]{Tracy Rook}
\author[b]{Charles-Antoine Claveau}
\author[a]{Pavaman Bilgi}
\affil[a]{Institute for Astronomy, University of Hawaiʻi at Mānoa, Hilo, HI, USA}
\affil[b]{Department of Astronomy, University of California, Berkeley, Berkeley, CA, USA}
\affil[c]{Gemini Observatory, National Optical-Infrared Astronomy Research Laboratory, Hilo, HI, USA}
\affil[d]{Leonardo UK, Southampton, UK}

\cftpagenumbersoff{figure}
\cftpagenumbersoff{table} 
\begin{document} 
\maketitle


\begin{abstract}

Linear-mode avalanche photodiodes (LmAPDs) are emerging large format infrared arrays designed for very low-flux astronomy, with potential applications in exoplanet spectroscopy with the Habitable Worlds Observatory. Like most infrared detectors, LmAPDs exhibit persistence, a transient detector background following illumination that can contaminate subsequent exposures. It can compromise faint-signal measurements and, in particular, prospective photon counting operations.

Here, we present laboratory measurements of persistence in science-grade $1k\times1k$ LmAPD arrays from Leonardo UK. We find that the persistence signal in these devices follows a multi-exponential decay, consistent with charge trapping models of other HgCdTe arrays in the literature. We report that the persistence amplitude is below one percent of the previously integrated illumination signal and that it has a timescale of an hour with a small longer-term component. Importantly, we find that persistence is amplified with avalanche gain, resulting in photon-like signals in the low readout noise regime. We also identify a dependence on wavelength and no clear dependence on operating temperature between 55 and 85 K. 

These observations constrain the electron release mechanisms of persistence and their location. They are consistent with trap-assisted tunneling as the main contributor, with defects in the absorber or at its interfaces as the candidate trapping sites. The longer-term component could be the result of atomic bond breaking.

\end{abstract}


{\noindent \footnotesize\textbf{*}Guillaume Huber,  \linkable{ghuber@hawaii.edu} }

\begin{spacing}{1}   

\section{Introduction}

Leonardo's linear-mode avalanche photodiodes (LmAPDs) were introduced in astronomical instrumentation in the early 2010s for wavefront sensing applications \cite{2012SPIE.8453E..0TF, 2014SPIE.9154E..19A} and are now under development for imaging and spectroscopy applications on wider format arrays. Unlike state-of-the-art HxRG arrays, the effective readout noise can be directly reduced by amplifying the photogenerated signal prior to readout by the avalanche effect, where a high-field region in the pixel multiplies the photoelectrons through impact ionization \cite{2025JATIS..11a1204B}.

Recent efforts in the development of LmAPDs have enabled very low noise levels such as simultaneous sub-electron readout noise, dark current $<0.001$ e-/s/pixel, glow $<0.01$ e-/frame/pixel and ultimately single photon detection capability on $1k\times 1k$ array at 70~K\cite{2024arXiv241109185C, 2024SPIE13103E..20H, 2026arXiv261000799H}. These results position LmAPDs as potential photon-counting detectors and an enabling technology for ultra-low-flux infrared astronomy.

At these low noise levels, other detector effects may limit performance in astronomical observations. Persistence is a residual transient detector signal following illumination and is one such effect that has been observed but not yet characterized in LmAPDs. While persistence can often be mitigated through appropriate observing strategies and post-processing procedures \cite{2014SPIE.9147E..7OI, 2015wfc..rept...16L, 2018AJ....156..125H}, it becomes a critical concern in high-contrast scenarios \cite{2021NatCo..12..922W}, such as the study of Earth-like exoplanets around nearby bright stars with the upcoming Habitable Worlds Observatory. In particular, the starlight suppression techniques expose the focal plane array to an extremely wide dynamic range, reducing the illumination by two to three orders of magnitude over a relatively short period of time as part of the high-order wavefront control loop, colloquially known as "digging the dark hole" \cite{2007OExpr..1512338G, 2025ARA&A..63..179K}. Even with the starlight perfectly suppressed, the resulting persistence from this procedure could still represent a major limitation for achieving the required contrast.  Although particularly important for high-contrast imaging, persistence affects many infrared observations because the residual signal from previous exposures can remain well beyond the original illumination sequence.

Persistence is governed by the semiconductor physics of the detector material and architecture. Understanding its physical origin is therefore essential both for predicting its impact on astronomical observations and for improving future detector designs. It is therefore crucial to characterize persistence: its amplitude, its timescales, and its dependence on various experimental and operating parameters in order to accurately assess its impact and develop appropriate mitigation strategies.

In this paper, we present experimental measurements of persistence on two science-grade $1k\times1k$ LmAPD arrays. Specifically, we investigate how persistence depends on illumination level and duration, avalanche gain, operating temperature, and illumination wavelength. These parameters are directly relevant to astronomical observations and probe different carrier generation, transport, and trapping processes believed to underlie persistence. The study reveals key characteristics of persistence and constrains possible physical origins in the device.

Section 2 introduces the physical mechanisms and mathematical description of persistence. Section 3 describes the laboratory setup and our persistence measurement procedure. Section 4 presents the experimental results and discusses their physical interpretation. Section 5 summarizes the main findings and future directions.

\section{Background on Persistence and LmAPDs}

\subsection{Trapped Charges in the Semiconductor Material}

\begin{figure*}
\centering
\begin{minipage}[c]{0.48\textwidth}
    \centering
    \includegraphics[height=5cm]{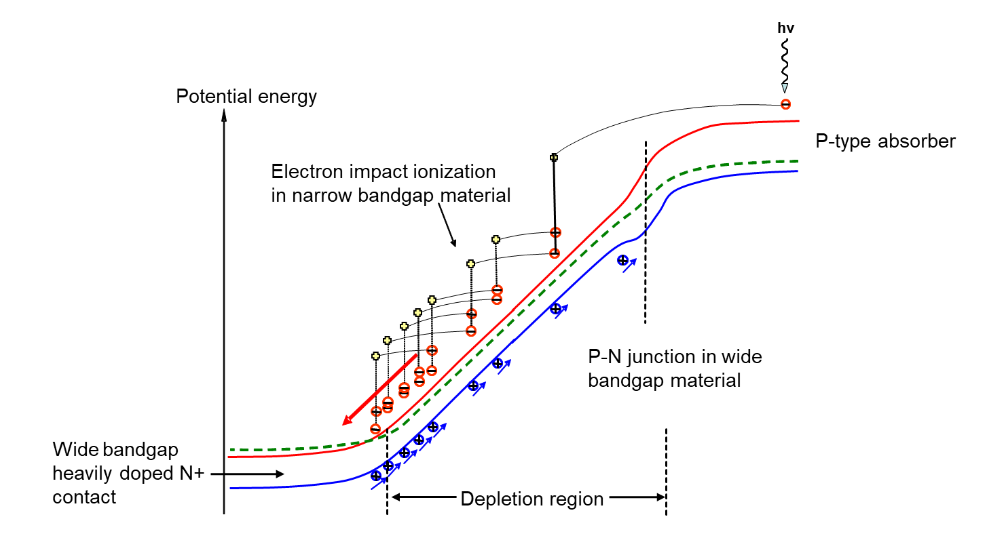}
\end{minipage}
\hfill
\begin{minipage}[c]{0.48\textwidth}
    \centering
    \includegraphics[height=5cm]{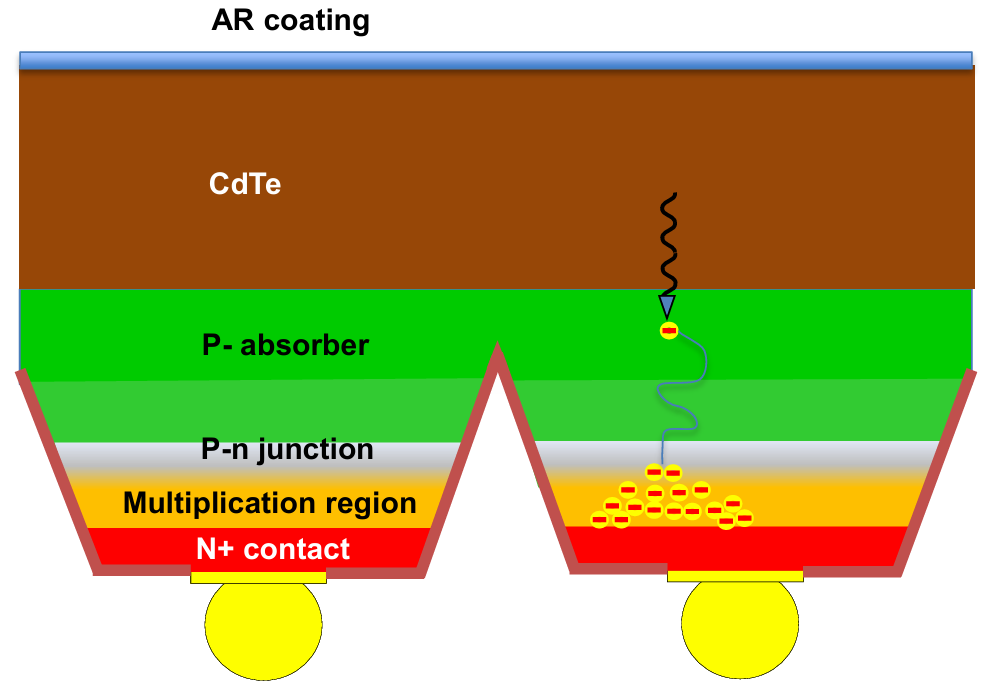}
\end{minipage}
\caption{\label{fig:lmpad}
Operating principle of LmAPDs. \textit{Left}: Potential energy diagram illustrating the avalanche process. \textit{Right}: LmAPD structure illustrating the conversion of a photon into a photoelectron in the HgCdTe absorber (green) and then its multiplication in the amplification region (orange). The bottom yellow feature are the indium bumps connecting the photodiodes to the multiplexer. (Original figure courtesy Leonardo).}
\end{figure*}

When a photon is absorbed in the LmAPD, it produces an electron that drifts into the amplification region, where it undergoes avalanche multiplication. The resulting electron packet is collected as a signal by the readout integrated circuit (ROIC) as shown in Figure \ref{fig:lmpad}. However, at any stage of that process, various mechanisms can lead to some electrons being trapped in the semiconductor. Those trapped charges can then be released on timescales extending to subsequent exposures, constituting a parasitic transient signal called persistence. This signal can be measured in dark exposures following illumination, where an excess dark current can be observed.

Persistence is widespread in HgCdTe detectors and is usually associated with charge trapping in the depletion region \cite{2008SPIE.7021E..0JS}. Photogenerated charge is captured by traps in the shrinking depletion region and after a reset frame, which restores the depletion width, trapped charge is slowly released, appearing as a signal during the subsequent exposures. Earlier work on InSb arrays had also developed a physically motivated picture of persistence based on surface traps, particularly at the passivation/semiconductor interface \cite{1998PhDT........17S}. In LmAPDs, various mechanisms could be responsible for persistence: electrons could be trapped in bulk semiconductor regions or at material interfaces, and their release could be due to thermal excitation or tunneling effects. More unusual effects, such as delayed multiplexer glow or atomic bond breaking, should also be considered. The remainder of this paper focuses on characterizing persistence and constraining the possible contributions of these processes.

\subsection{Mathematical Model}
\label{sect: math}

Empirically, persistence in infrared sensors manifests as an exponentially decaying signal in dark exposures following illumination. It is typically modeled by a sum of two or three exponential components, as it provides a good fit to the data \cite{2008SPIE.7021E..0JS, 2018SPIE10709E..1BR, 2020JATIS...6d6001M, 2022SPIE12191E..1OL}. These exponential components are sometimes interpreted as arising from different trap populations with distinct emission timescales, although the complete physical description of persistence might be more complex \cite{2022JEMat..51.5586L}.

The exponential behavior results directly from the kinetic assumption that each occupied trap has a constant probability per unit time of releasing its carrier. Mathematically, let $N(t)$ denote the number of occupied traps in a given population at time $t$, with $N(0)=N_0$ at the start of the post-illumination exposure. If every occupied trap emits independently with the same emission rate $\alpha=1/\tau$, then over a short interval $dt$,

\begin{equation}
    dN = -\alpha Ndt \, ,
\end{equation}

which leads to the differential equation

\begin{equation}
    \frac{dN}{dt} = -\frac{N}{\tau} \, ,
\end{equation}

whose solution is

\begin{equation}
    N(t) = N_0 e^{-t/\tau} \, .
\end{equation}

The persistence signal in LmAPDs is likewise accurately described by a sum of decaying exponentials. Accordingly, we adopt the same exponential formalism throughout this paper. The fact that LmAPD persistence follows the conventional exponential model also suggests that existing persistence characterization, calibration, and correction techniques developed for other HgCdTe arrays can be adapted for LmAPDs.

\subsection{Dark Signal in LmAPDs}
\label{sec:dark}

Persistence is measured as an excess signal above the detector background following illumination. Interpreting these measurements therefore requires distinguishing persistence from the two main components of the LmAPD dark signal:
\begin{itemize}
\item \textbf{Dark current} arises from electrons generated within the semiconductor and accumulates with integration time, giving a rate expressed in $\mathrm{e^{-}/s/pixel}$. Thermal generation is suppressed by cooling, whereas trap-assisted tunneling is strongly enhanced by the electric field at high gain. Tunneling proceeds through defect states within the bandgap, which can be pictured as a local change in the bandgap through which electrons can tunnel into the conduction band. The graded bandgap of the science-grade LmAPDs is designed to confine dark current generation in low gain regions, such that the resulting electrons experience minimal avalanche multiplication \cite{2025JATIS..11a1204B}.

\item \textbf{Multiplexer glow} originates from photons emitted by the readout integrated circuit and absorbed in the HgCdTe. For a fixed readout configuration, its accumulated contribution scales with the number of reads and is therefore expressed in $\mathrm{e^{-}/frame/pixel}$. Measurements indicate that glow electrons undergo less amplification than externally generated photoelectrons, consistent with absorption within the multiplication region \cite{2024SPIE13103E..20H}.
\end{itemize}

The amplification experienced by a carrier depends on its origin within the device. Photoelectrons generated in the absorber traverse the multiplication region and experience the full avalanche gain, whereas electrons generated in the multiplication region undergo only partial amplification, and electrons generated below the multiplication region see no amplification. Consequently, the dark current and multiplexer glow do not experience the same gain as photoelectrons.  Thus the effective (or, input-referred) dark current and glow are reduced as $DC\rightarrow DC/M^2$ and $G \rightarrow c^2G$, respectively, where $M$ is the avalanche gain and $c$ is the fraction of the avalanche gain the glow experiences. In this work, we solely use the input-referred levels, allowing for direct comparison with the astronomical signal. \footnote{This can be seen from the signal-to-noise ratio.  After multiplication with a gain $M$, the astronomical signal is $M f t$, where $f$ is the incident photon rate and $t$ the exposure time; the photon noise variance is $M^2 f t$; the dark current variance is $DC\,t$, as it is unamplified; the glow variance is $c^2 M^2 G$, where $G$ is the number of glow electrons and $c$ is the fraction of the gain they experience; and the read noise variance is $RN^2$ (again, unamplified).  The SNR is then $\mathrm{SNR} = M f t / \sqrt{M^2 f t + DC\,t + c^2 M^2 G + RN^2} = f t / \sqrt{f t + (DC/M^2)\,t+ c^2 G + (RN/M)^2}$, where the second form divides the numerator and denominator by $M$.  Referred to the input, the dark current and read noise variances are suppressed by $M^2$, and the glow to $c^2 G$.  For simplicity, this ignores the excess noise factor, which increases the photon and glow variance terms by a small amount.}



\section{Methods}

\subsection{Laboratory Setup}

\begin{figure}
\begin{center}
\begin{tabular}{c}
\includegraphics[height=8cm]{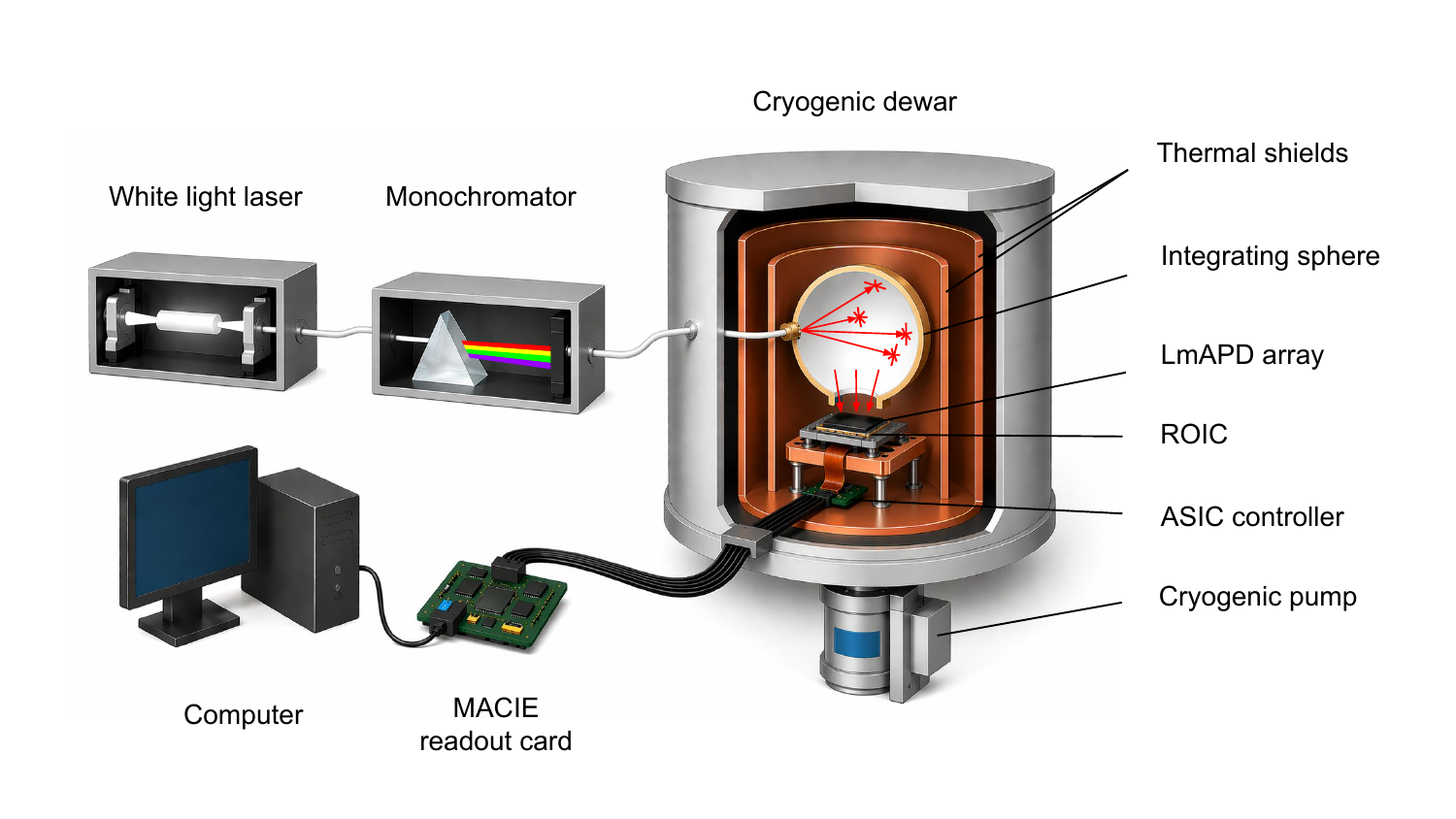}
\end{tabular}
\end{center}
\caption 
{ \label{fig: lab}
Illustration of the LmAPD laboratory setup highlighting the illumination chain, dewar, and readout chain.} 
\end{figure}

\begin{figure}
\begin{center}
\begin{tabular}{c}
\includegraphics[height=8cm]{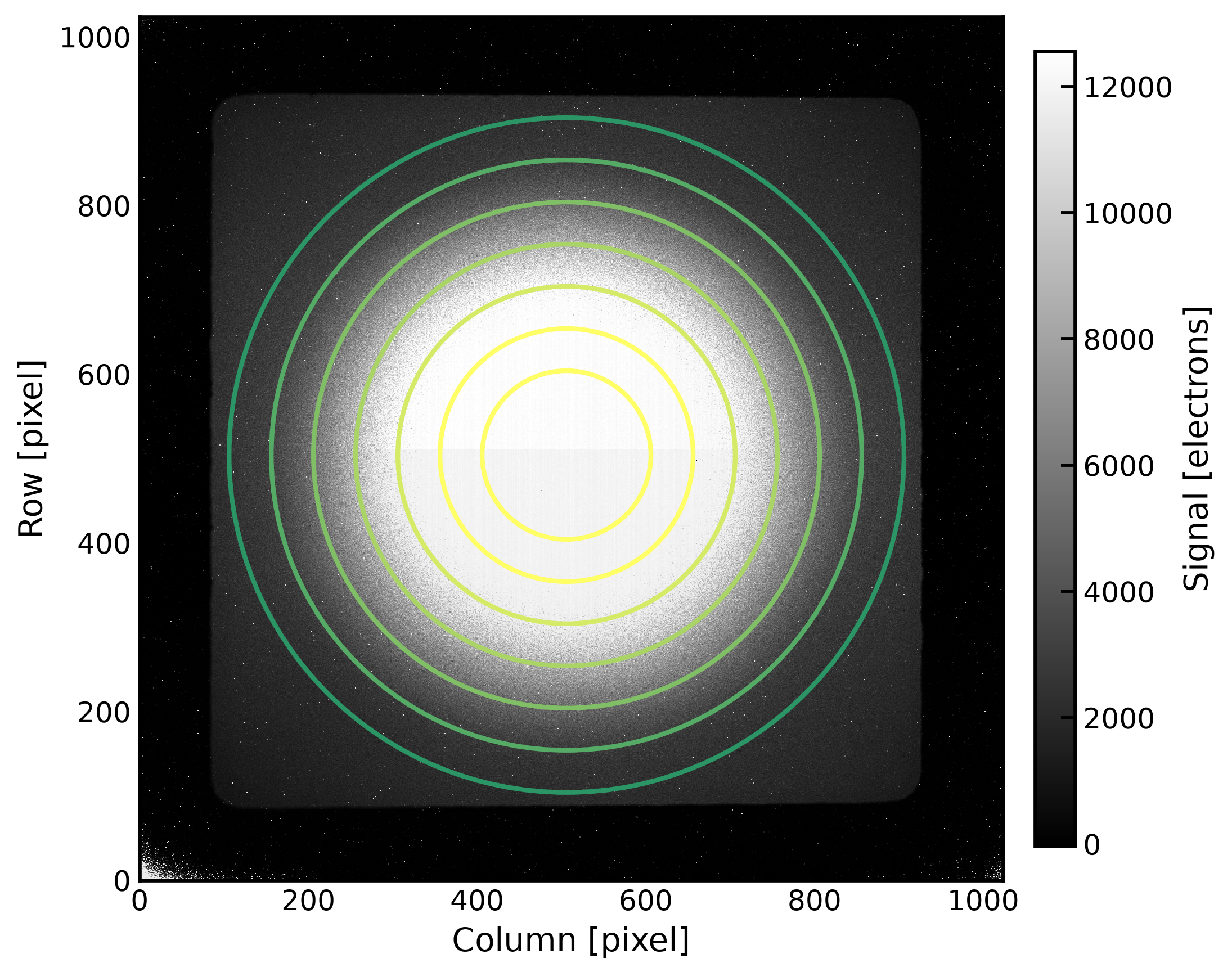}
\end{tabular}
\end{center}
\caption 
{ \label{fig: rings}
Final illumination frame at 75 K and 10 V bias under 1300 nm illumination, with signal expressed in electrons. Colored circles mark the 5-pixel-wide annuli used to extract median illumination and persistence signals at different distances from the illumination center. Dark edges correspond to the masked region which does not receive any light.} 
\end{figure}

Our experimental setup is shown in Fig. \ref{fig: lab}. The detector is housed in a helium cryo-cooled vacuum dewar with millikelvin stability and a pressure below $10^{-6}$ Torr. Illumination is provided by a supercontinuum white-light laser whose repetition rate can be adjusted to deliver a tunable photon flux with sub-percent stability. Prior to entering the cryostat, the light passes through a monochromator with a 5 nm bandwidth for wavelength selection, which is also equipped with a shutter. The beam is then coupled into the cryogenic chamber through an optical fiber and directed into an integrating sphere, producing a halo-shaped illumination pattern on the detector, as shown in Fig.\ref{fig: rings}. A background of fewer than a few photoelectrons per pixel per day enables sensitive measurements of persistence. A mask covers the detector edges, providing 100-pixel-wide reference areas shielded from external illumination.

The detector is controlled, and its output is digitized by a SIDECAR ASIC \cite{2005SPIE.5904..293L} which communicates with the control computer through a MACIE interface card. An external power supply sets the detector bias voltage, which controls the avalanche gain.

We used two science-grade $1k\times1k$ LmAPD arrays issued from the production run. The arrays have identical detector properties except for multiplexer glow, which is lower in one array because an additional metal layer shields the photosensitive region from light emitted by the readout circuitry \cite{2024SPIE13103E..20H}. Both arrays exhibited the same persistence behavior and were used interchangeably throughout this study.

\subsection{Measurement Procedure}

Because persistence is a history-dependent, multi-parameter phenomenon, we adopt a standardized and easily repeatable testing procedure that allows individual parameters to be probed independently while minimizing cross-contamination between successive measurements.

\begin{figure}
\begin{center}
\begin{tabular}{c}
\includegraphics[height=5cm]{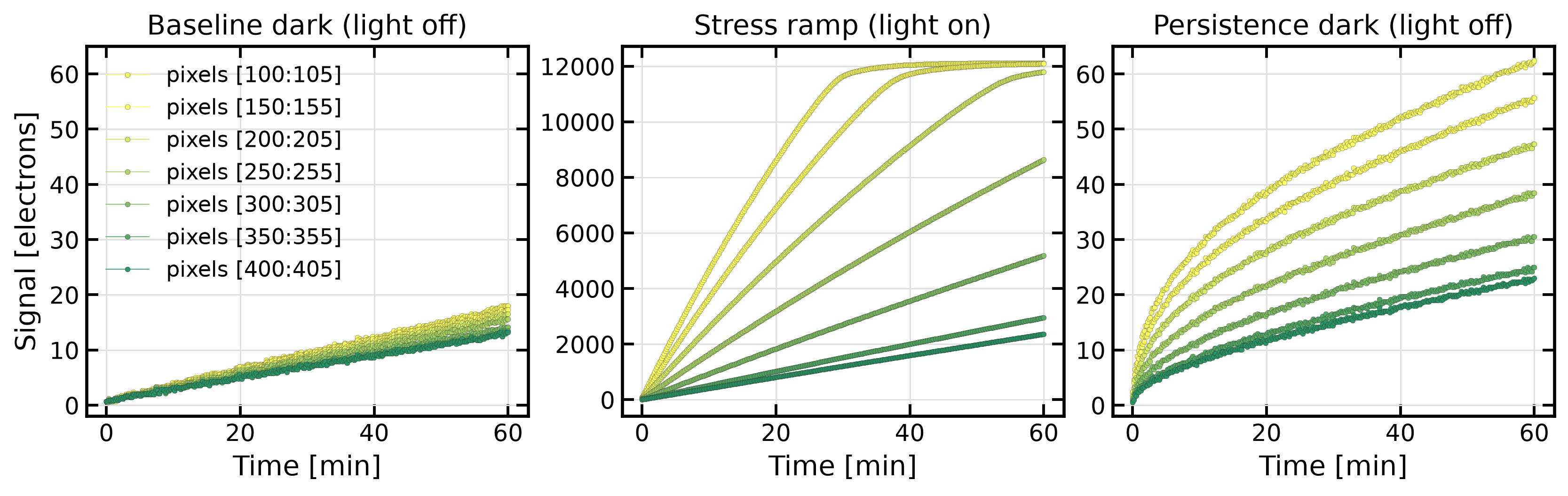}
\end{tabular}
\end{center}
\caption 
{ \label{fig: 3 steps}
Baseline dark, illumination, and post-illumination persistence ramps at 75 K and 10 V under 1300 nm illumination. Curves show median signals within the concentric annuli indicated in the illumination image from Fig.\ref{fig: rings}, with matching colors identifying each annulus. The small discrepancy between the baseline darks or different annuli is due to longer-term persistence discussed in Sec.\ref{sec: long pers}. Saturation of some illumination ramps is relevant to practical astronomical observations and is not expected to affect the persistence measurements, provided the photodiodes remain fully depleted. }
\end{figure}

Fig.\ref{fig: 3 steps} represents the three steps of the measurement procedure. First, we take a baseline dark exposure, which serves as a reference for the dark signal. Then, we illuminate the device while integrating, inducing persistence. Finally, another dark exposure is acquired, which contains the persistence signal. Unless otherwise stated, each phase begins with a reset and consists of a one-hour ramp containing 348 nondestructive reads. Between tests, we leave the detector idle for several hours to reduce any remaining persistence.

To measure the persistence amplitude, we first subtract the baseline dark ramp to isolate the persistence signal from the dark signal. This subtraction is done for each pixel. We then compute spatial medians of the corrected ramps within the region of interest and fit the resulting integrated persistence signals using the triple exponential model of Section \ref{sect: math}

\begin{equation}
    s(t) = \sum_{i=1}^{3} A_i \left[1 - \exp\left(-\frac{t}{\tau_i}\right)\right] \, ,
\end{equation}

and we define the persistence amplitude as the sum of the three exponential amplitudes

\begin{equation}
    A = A_1 +A_2 + A_3 \, .
\end{equation}

The persistence current is the derivative of the above

\begin{equation}
    i_p(t) = \sum_{i=1}^{3} \frac{A_i}{\tau_i} \exp\left(-\frac{t}{\tau_i}\right) \, ,
\end{equation}

with units of electrons/pixel/second, like dark current.  However, this persistence current, as we will see, is fully amplified and does not reduce with higher gain.

\begin{figure}
\begin{center}
\begin{tabular}{c}
\includegraphics[height=9cm]{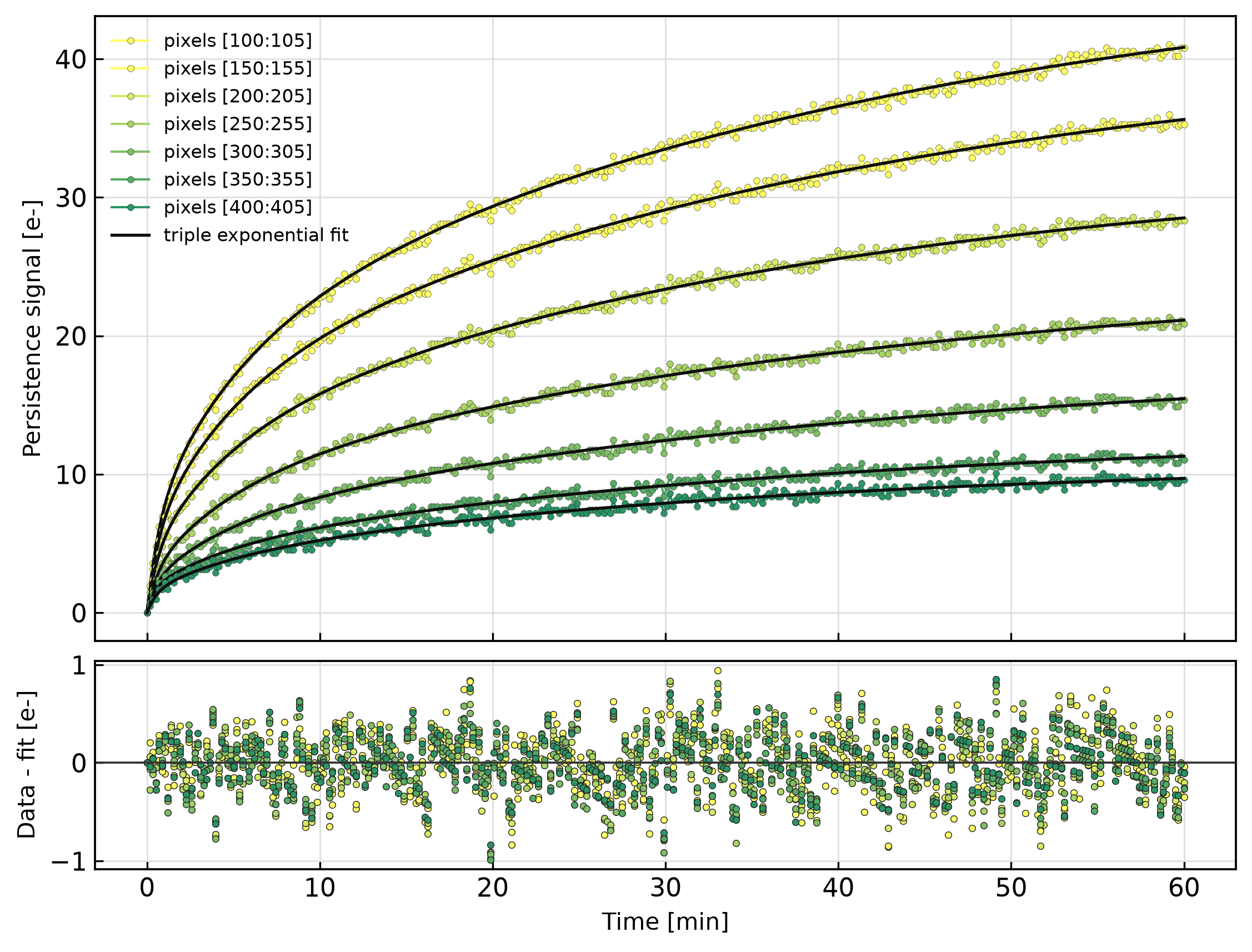}
\end{tabular}
\end{center}
\caption 
{ \label{fig: pers fit}
Dark-corrected persistence (corresponding to the persistence ramps minus the baseline dark ramps in Fig.\ref{fig: 3 steps}) at 75 K and 10 V following 1300 nm illumination. \textit{Top}: accumulated persistence signals in concentric annuli. Colors identify the annuli; black curves show triple-exponential fits. \textit{Bottom}: corresponding residuals, expressed as data minus fit. } 
\end{figure}

The model accurately reproduces the measured LmAPD persistence, with subelectron residuals and no apparent systematic structure, as shown in Fig.\ref{fig: pers fit}. Summing its amplitudes combines the three components into a single metric for comparing persistence across experimental conditions, without requiring their interpretation as distinct trap populations. It also provides an estimate of the total persistence amplitude beyond that of the one hour integration.

As explained in Sec.\ref{sec:dark}, we adopt units of input-referred electrons, converted from output Analog-to-Digital-Units (ADUs) using the detector conversion gain from photon transfer measurements \cite{2007ptd..book.....J}.

\section{Results}

\subsection{Dependence on Illumination Level}

The first apparent property of persistence is the dependence of its amplitude on the incident fluence (total photons) during the illumination phase. This is readily visible as the persistence pattern on the array reproduces the halo-shaped illumination pattern shown in Fig.\ref{fig: rings}. The central region exposed to more light during the illumination phase subsequently presents a stronger persistence response. Because of this spatial non-uniformity, different illumination levels can be measured simultaneously within a single test using iso-flux rings.

\begin{figure}
\begin{center}
\begin{tabular}{c}
\includegraphics[height=6cm]{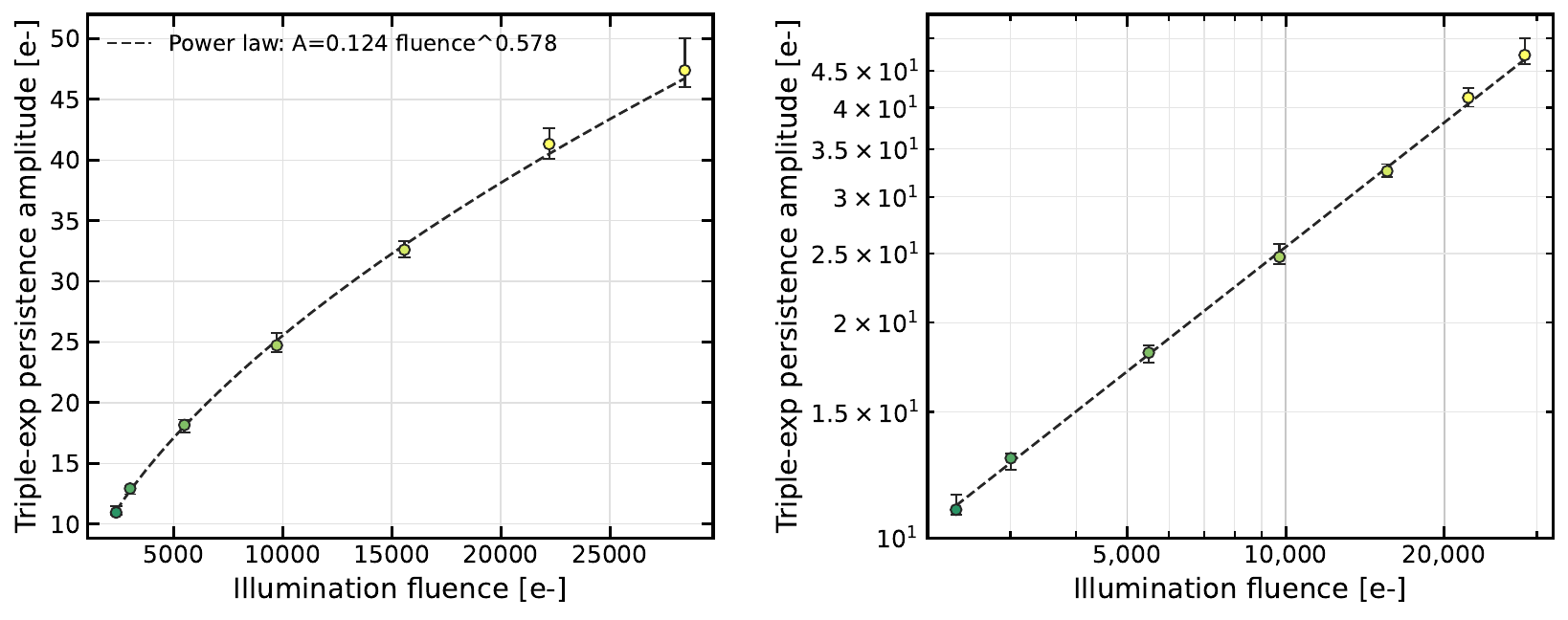}
\end{tabular}
\end{center}
\caption 
{ \label{fig: linearity}
Total fitted persistence amplitude, $A=A_1+A_2+A_3$, versus illumination fluence at 75 K and 10 V under 1300 nm illumination, shown on linear (\textit{left}) and logarithmic (\textit{right}) axes. Colors identify the concentric annuli. The stress flux in each annulus is estimated from a linear fit to the first 30 frames of its spatial-median, and then multiplied by the one hour exposure time to obtain the fluence. Error bars represent central 90\% bootstrap intervals obtained by resampling pixels within each annulus; dashed curves show a power law fit.} 
\end{figure}

In many infrared detectors, persistence amplitude follows a linear trend with illumination fluence until saturating \cite{2019JATIS...5c6004T, 2020JATIS...6d6001M, 2022SPIE12191E..1OL}. Here, we find that the persistence amplitude of LmAPDs follows a power law with the illumination fluence, with an exponent of approximately $0.58$, as shown in Fig.\ref{fig: linearity}. In conventional HxRG detectors, the increase of persistence with illumination is commonly associated with the depletion region shrinking as photoelectrons accumulate, exposing more traps to mobile carriers in the expanding undepleted volume \cite{2008SPIE.7021E..0JS}. In contrast, LmAPDs are fully depleted under nominal operating bias voltages, such that the increase in persistence cannot be attributed to an illumination-driven change in the depleted volume. Instead, the sublinear response is consistent with progressively filling a finite population of traps already accessible to the photogenerated electrons. Indeed, consider a fixed population of $N_i$ initially empty traps, and let $n(N_e)$ be the number of filled traps after $N_e$ photoelectrons have been generated. If each empty trap has a constant capture probability $\beta$ per photoelectron then, assuming negligible release during illumination,

\begin{equation}
    \frac{dn}{dN_e} = \beta [N_i - n(N_e)] \, ,
\end{equation}


which is positive. The resulting curvature is then:

\begin{equation}
    \frac{d^2 n}{dN_e^2}
    = -\beta \frac{dn}{dN_e}
    \leq 0 \, .
\end{equation}

Hence, in this simplified framework, the total persistence amplitude (the total number of filled traps at the end of the previous exposure) increases sublinearly with the number of photoelectrons generated during that exposure.

Despite this dependence on illumination, the persistence signal remains small in relative terms. Throughout the range explored here, the persistence amplitude remains below 1\% of the integrated illumination signal. The largest relative persistence is $0.47\%$, observed in the outer ring of the illumination pattern, where an integrated illumination of 2340 e- produces a persistence amplitude of 11 e-. Although the relative persistence response is small, dozens of electrons over the span of an hour could still represent a significant obstacle for the lowest flux observations \cite{2016PASP..128b5003R}.

\begin{figure}
\begin{center}
\begin{tabular}{c}
\includegraphics[height=6cm]{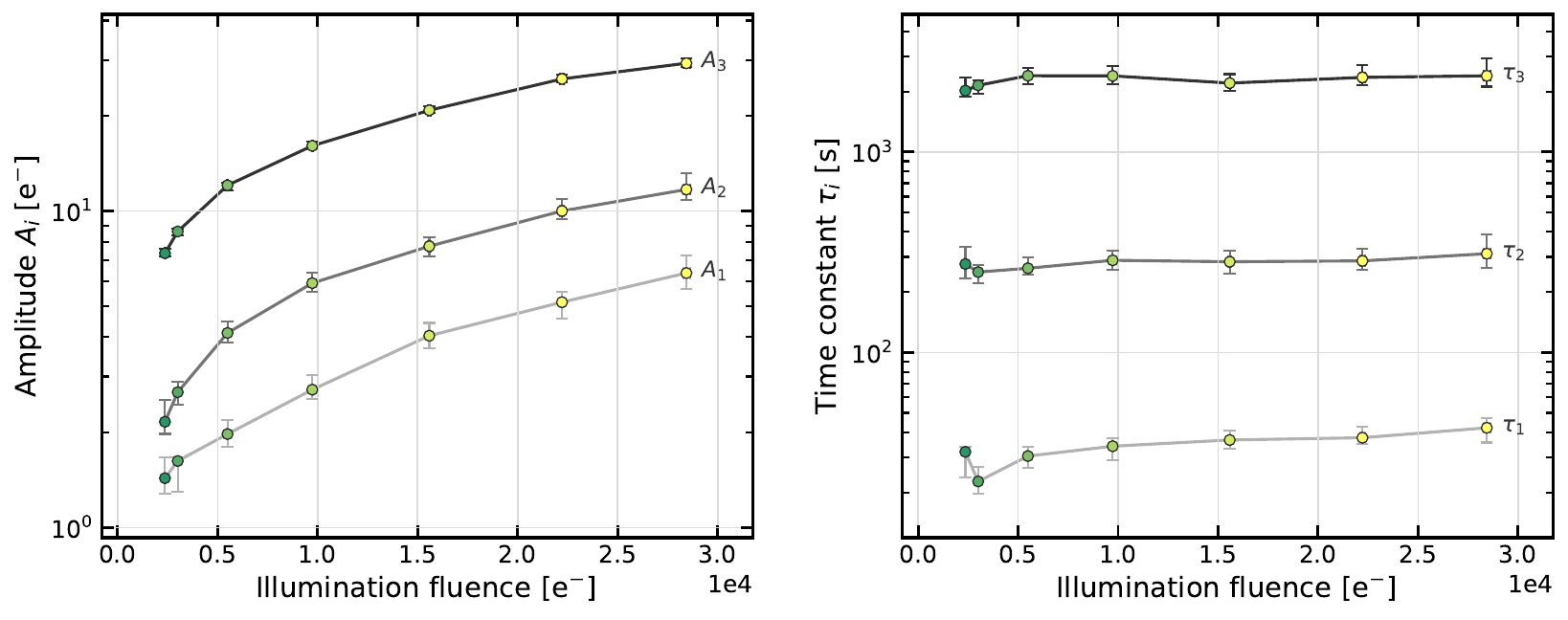}
\end{tabular}
\end{center}
\caption 
{ \label{fig: amp tau}
Individual fitted persistence amplitudes, $A_i$ (\textit{left}), and  time constants, $\tau_i$ (\textit{right}), versus illumination fluence at 75 K and 10 V under 1300 nm illumination. Colors identify the concentric annuli. Error bars represent central 90\% bootstrap intervals from pixel-resampling realizations within each annulus.} 
\end{figure}

Fig.\ref{fig: amp tau} separates this relative persistence response into the three fitted exponential components. This representation shows that the sublinear trend exposed above is common to all three components. It also reveals that the longer-timescale components contribute more than the shorter ones, with approximately $A_3 = 3\times A_2 $ and $A_2= 2\times A_1$. For example, when the preceding exposure generates more than 5000 photoelectrons, the slowest component alone contributes more than 10~e- to the integrated persistence, with a characteristic release time $\tau_3$ of about 2000~s. The three time constants vary comparatively little with fluence and are broadly consistent with those obtained across the tests presented in this paper, spanning tens, hundreds, and thousands of seconds. These measurements provide a quantitative empirical description of the persistence signal without being assigned to distinct trap populations.

\subsection{Temporal Response of Persistence}

The timescale of persistence determines how the detector background evolves after illumination and provides insight into the physical mechanisms responsible for the residual signal.

In some HgCdTe arrays, the characteristic persistence timescale increases with the duration of the preceding illumination or soak time \cite{2008SPIE.7021E..0JS, 2019JATIS...5c6004T}. This behavior is interpreted as an increase in the relative contribution from traps with longer release time constants, whose trapped charge builds up over longer timescales.

\begin{figure}
\begin{center}
\begin{tabular}{c}
\includegraphics[height=6.3cm]{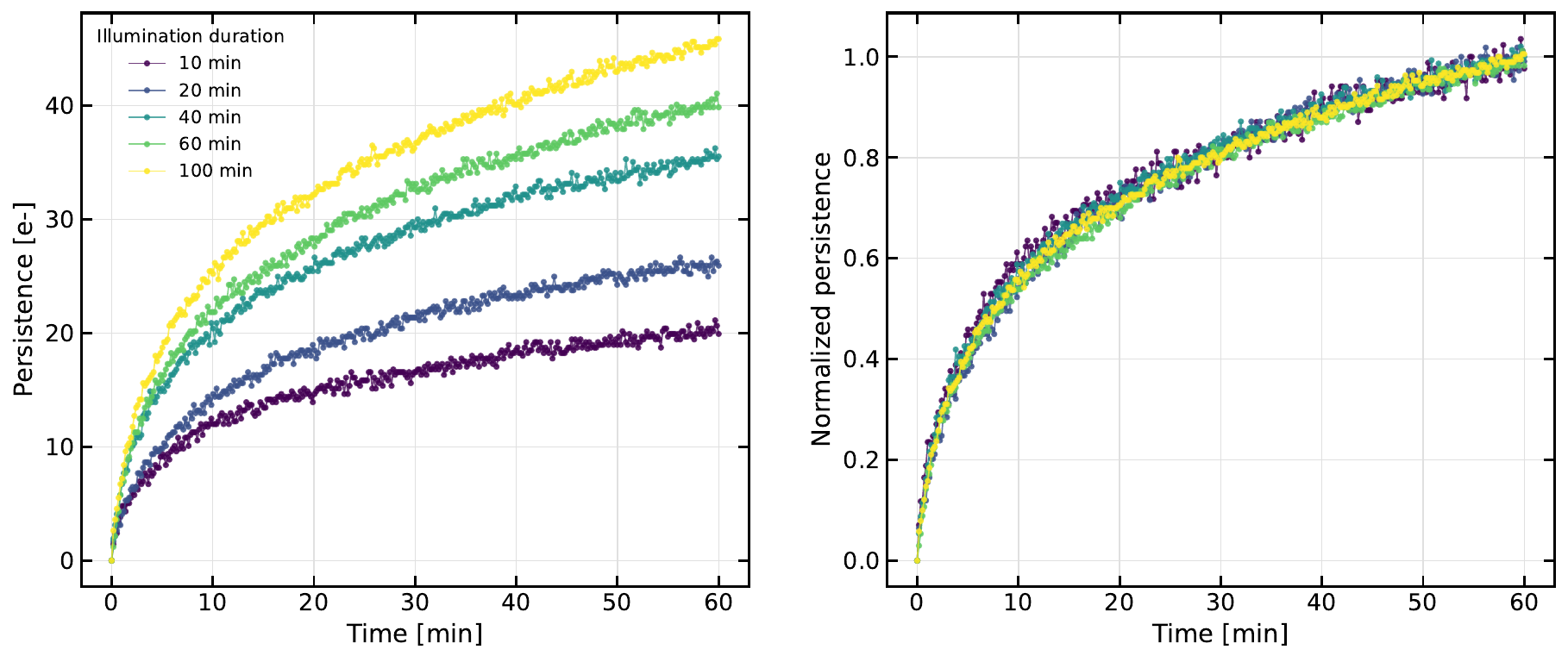}
\end{tabular}
\end{center}
\caption 
{ \label{fig: tau}
Persistence following different illumination durations at 70 K and 10 V, with 1500 nm photons. \textit{Left}: persistence signals, shown as spatial medians within a uniformly illuminated $100 \times 100$ pixel region. Colors indicate different durations of the illumination phase. \textit{Right}: the same signals normalized by their median value over the final five frames, allowing comparison of their temporal evolution.} 
\end{figure}

We investigate this dependence in LmAPDs by repeating our measurement  procedure at fixed illumination flux while varying the illumination duration. As shown in Fig. \ref{fig: tau}, longer illumination produces a larger persistence amplitude, consistent with more traps being filled during the stress phase due to the increased fluence. However, the normalized persistence curves overlap closely, indicating that the temporal response remains unchanged within the tested range. Thus, longer illumination does not measurably enhance the relative contribution of slower components, in contrast to the duration-dependent decay reported for the HgCdTe arrays discussed above.


\subsection{Amplification of Persistence}

The dependence of persistence amplitude on avalanche gain can help locate the source of persistence relative to the multiplication region. To investigate this, we repeat our standardized test with fixed illumination flux, duration, and bias voltage during the stress phase (keeping the number of generated photoelectrons constant), while varying the bias voltage of the persistence phase which sets the avalanche gain.

\begin{figure}
\begin{center}
\begin{tabular}{c}
\includegraphics[height=6.2cm]{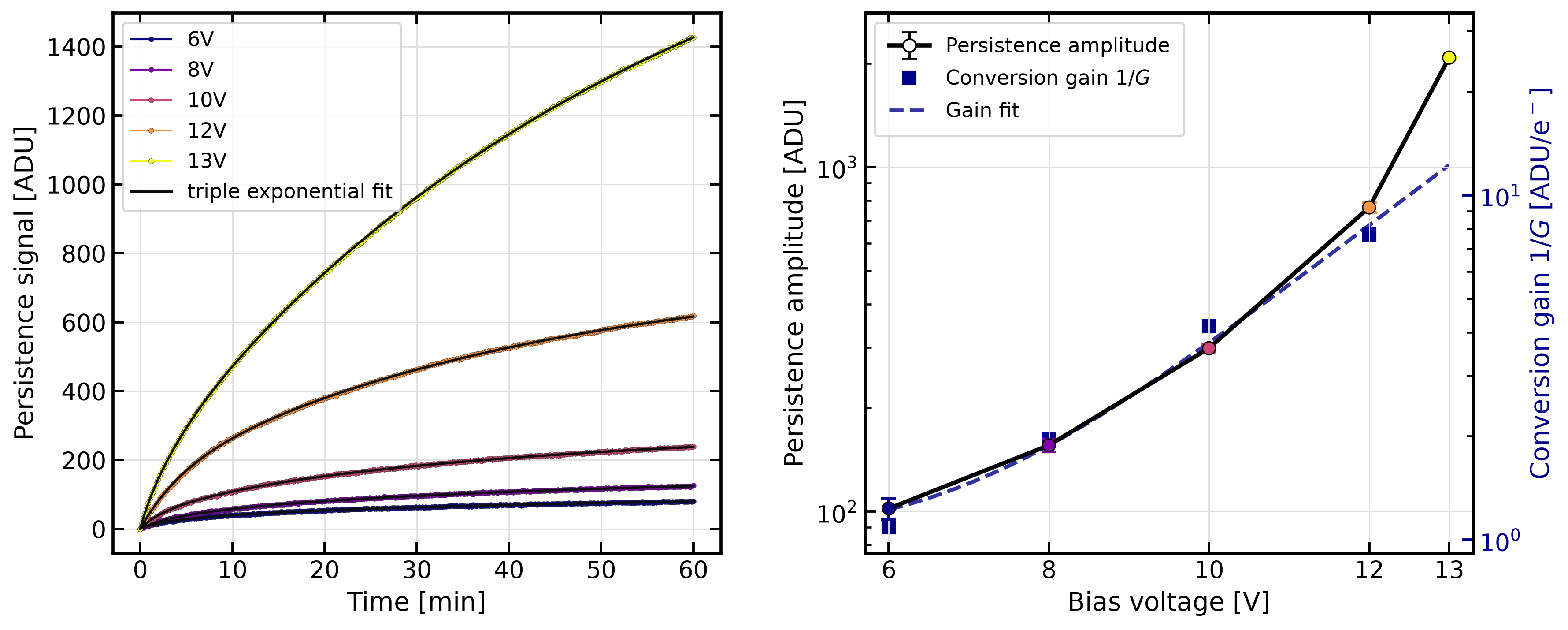}
\end{tabular}
\end{center}
\caption 
{ \label{fig: pers vs BV}
Dependence of persistence on detector bias at 70 K under constant 1500nm illumination. \textit{Left}: output-referred persistence signals within a $100 \times 100$ pixel region uniformly illuminated, shown as spatial medians. Colors indicate bias voltage; black curves show triple-exponential fits. \textit{Right}: total fitted persistence amplitude versus bias voltage (black line, colored circles; left axis), compared with the independently measured conversion gain (squares; right axis). The dashed curve shows a fit of the LmAPD gain model to the conversion gain measurements at 6–12 V. The logarithmic vertical axes have equal multiplicative spans, with their relative normalization chosen for visual comparison. Error bars represent \(1\sigma\) uncertainties from the fit covariance and decrease at higher bias as the SNR improves, despite increasing asymmetry in the pixel-level persistence distribution (see text).} 
\end{figure}

As shown in Fig.\ref{fig: pers vs BV}, the output-referred persistence amplitude initially increases in proportion to the conversion gain, which is proportional to the avalanche gain via a constant electronic factor. This scaling supports an origin upstream of the multiplication region, with released electrons undergoing the same amplification as photoelectrons. By contrast, persistence originating downstream of the multiplication region would remain unamplified and would not increase with bias voltage.

\begin{figure}
\begin{center}
\begin{tabular}{c}
\includegraphics[height=6cm]{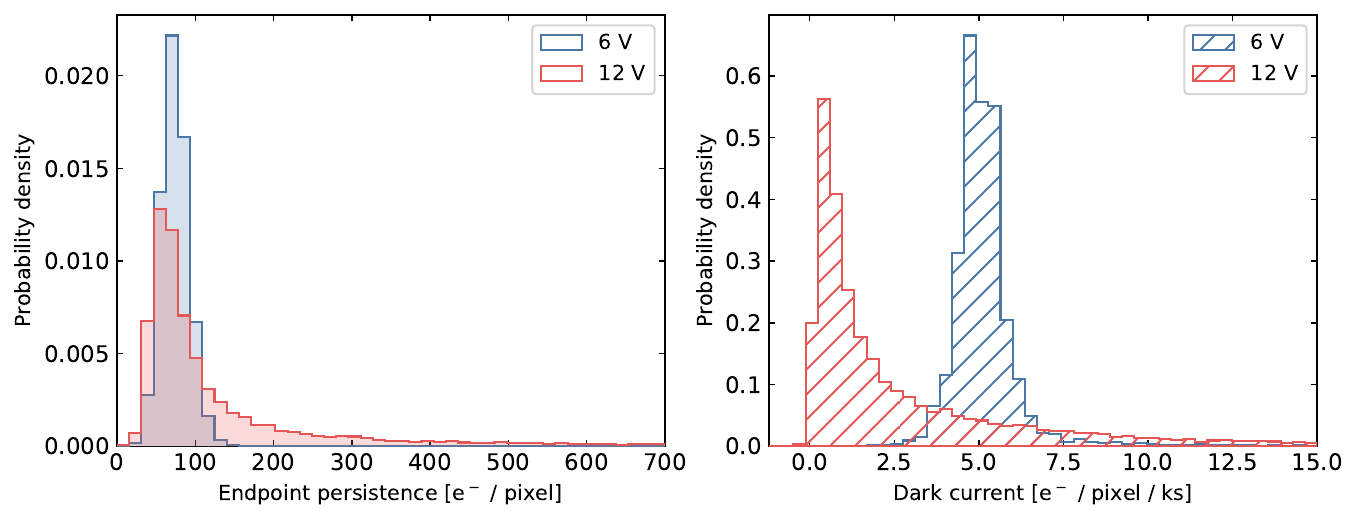}
\end{tabular}
\end{center}
\caption 
{ \label{fig: pers and DC}
Persistence and dark-current distributions at 70 K for detector biases of 6 V and 12 V. \textit{Left}: persistence endpoints amplitudes in electrons within a uniformly illuminated $100 \times 100$ pixel region, measured per pixel as the difference between the median of the final three frames and the first frame of the persistence ramp (since the exponential fitting is only appropriate when averaging many pixels, not for single pixel data). \textit{Right}: dark-current distributions within a masked $200 \times 80$ pixel region. Histograms are normalized to unit area over the displayed ranges. Both distributions are approximately symmetric at 6 V, whereas at 12 V they exhibit pronounced high-signal tails. Because dark current is mostly unamplified, the core of the distribution decreases at higher gain, with the hot pixel tail appearing due to tunneling.} 
\end{figure}

At higher bias voltages, we find that persistence increases faster than the conversion gain, indicating that avalanching alone cannot account for the observed increase. This departure occurs in the same bias voltage regime in which tunneling becomes the dominant dark current contributor. Concurrently, the pixel-to-pixel distribution of persistence amplitude at high bias is asymmetrical, with a hot-pixel high amplitude tail, analogous to the high bias dark current distribution as seen in Fig.\ref{fig: pers and DC} due to tunneling.

Together, these observations support a tunneling contribution to the high-bias persistence response by which additional electrons could tunnel into traps. One possible mechanism is a transient redistribution of the electric field caused by the avalanche charge, which enhances trap-assisted tunneling within the depletion region. The resulting additional electrons would undergo position-dependent avalanche multiplication, increasing the persistence signal beyond that expected from amplification of the released electrons alone.

\begin{figure}
\begin{center}
\begin{tabular}{c}
\includegraphics[height=9cm]{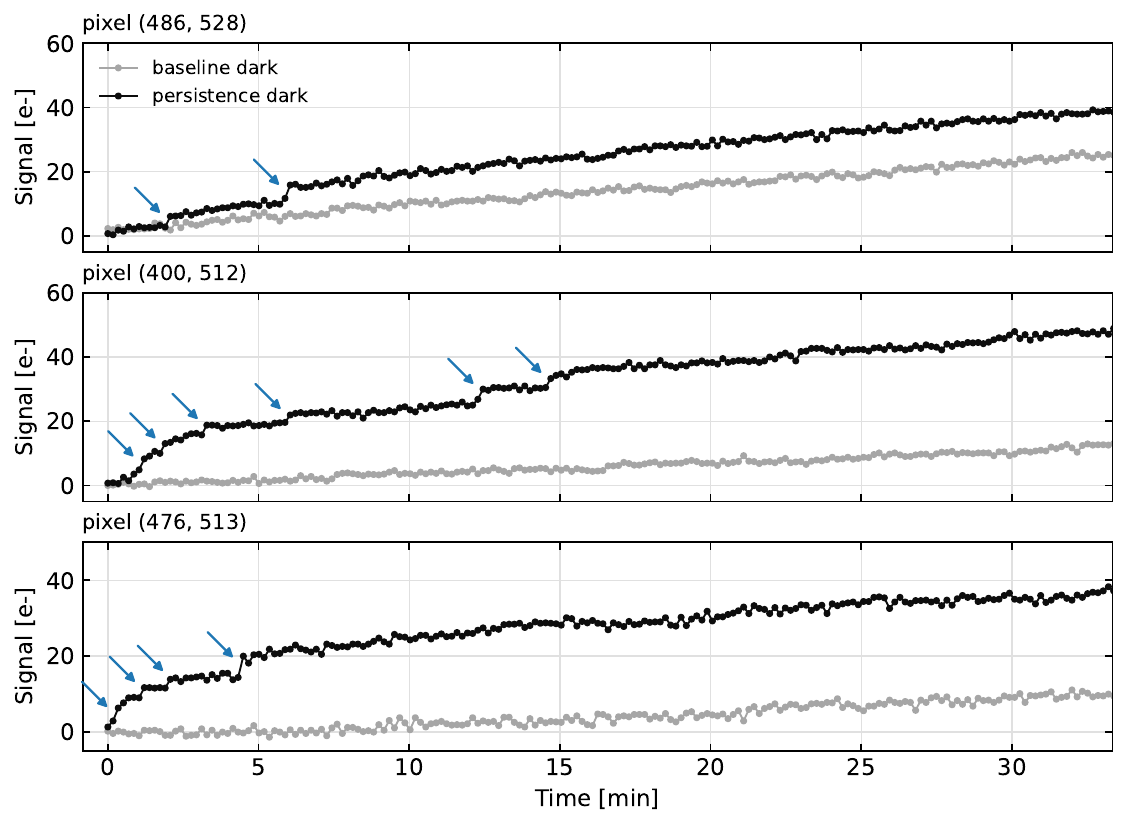}
\end{tabular}
\end{center}
\caption 
{ \label{fig: jumps}
Baseline dark and persistence signals for three representative pixels at 55 K and 12 V following 1700 nm illumination. Each panel compares the baseline dark ramp (gray) with the persistence ramp (black), blue arrows highlight persistence events manifesting as steps in the persistence ramps. Pixel coordinates are indicated in each panel. Signals are converted to input-referred electrons using the array-averaged conversion gain; pixels with higher gain therefore have overestimated jump amplitudes.} 
\end{figure}

Individual persistence events can also be resolved at high avalanche gain. At a bias voltage of 12 V, the amplification is sufficient for individual photoelectrons to produce detectable steps above the readout noise \cite{2026arXiv261000799H}. Fig.\ref{fig: jumps} compares single-pixel persistence ramps with their corresponding baseline dark ramps. The persistence ramps exhibit large discrete jumps, distinguishable from the readout noise scatter and the largely unamplified glow and dark current, demonstrating the avalanche multiplication of the persistence events. The largest jumps are also consistent with the possible contribution of additional tunneling electrons discussed above. Combined with the proportionality between persistence amplitude and avalanche gain, these observations support full avalanche multiplication and an upstream origin, consistent with trapping in or near the absorber.

To our knowledge, these measurements provide the first direct time-domain resolution of individual charge-release events associated with image persistence in HgCdTe infrared arrays. They reveal the discrete events underlying the smooth exponential persistence decay measured by averaging over many pixels: individual electrons are released at stochastic times, while their ensemble release rate decreases as the trapped population is depleted. Beyond providing insight into the physics of persistence, these observations highlight a significant challenge for the photon-counting sensitivity sought in the lowest flux applications \cite{2016JATIS...2d1212R}. Persistence electrons undergo the same avalanche multiplication as photogenerated electrons and can therefore produce indistinguishable detection events, contributing spurious counts to the astronomical signal.

\subsection{Wavelength Dependence of Persistence}

Preliminary tests with broadband illumination caused a stronger persistence response than expected by Leonardo, with amplitudes of over 100 electrons. This motivated an investigation of the wavelength dependence of persistence, particularly near the $0.8 \: \mu m$ shortwave cutoff due to the presence of the CdTe buffer.

\begin{figure}
\begin{center}
\begin{tabular}{c}
\includegraphics[height=6cm]{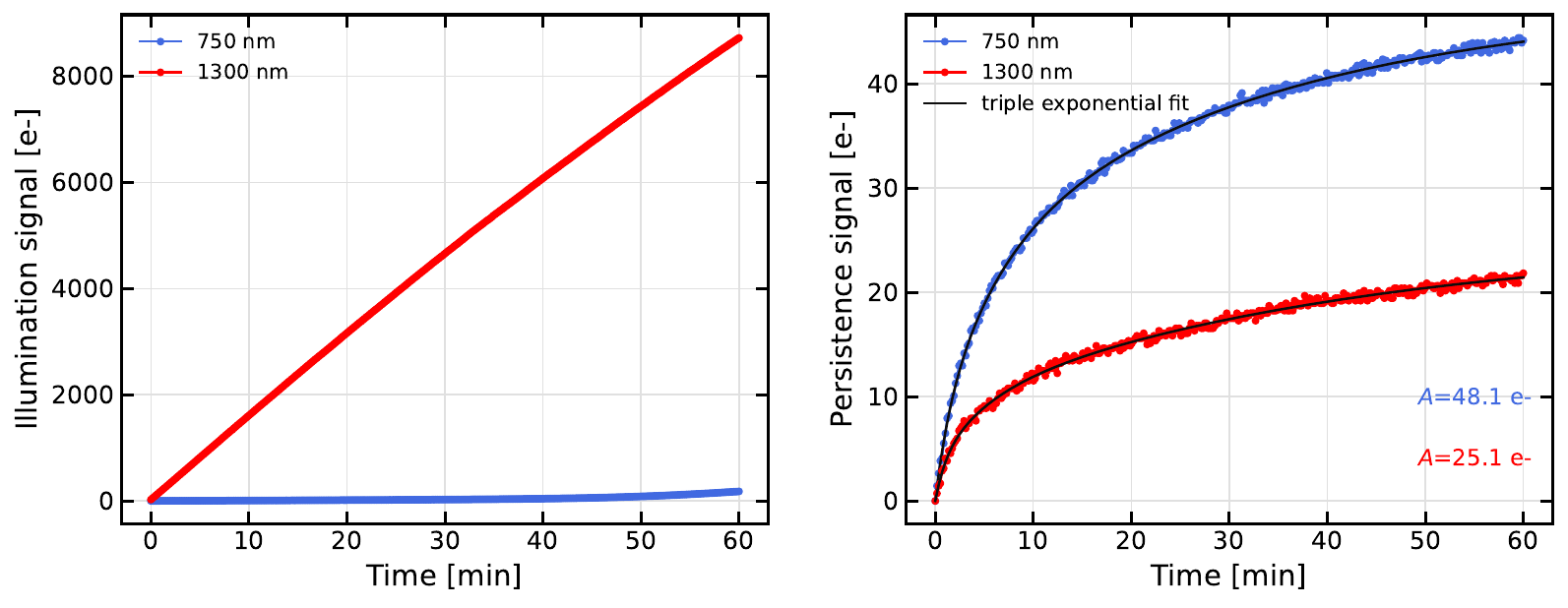}
\end{tabular}
\end{center}
\caption 
{ \label{fig: 750 vs 1300nm}
Illumination and persistence signals at 55 K and 10 V for 750 nm (blue) and 1300 nm (red) illumination, shown as spatial medians within the innermost analysis annulus. \textit{Left}: illumination ramps. \textit{Right}: persistence signal with triple-exponential fits in black. Annotations give the total fitted persistence amplitudes.} 
\end{figure}

In this test, the device is illuminated at 750 nm, just below the short-wavelength cutoff of the device, and  at 1300 nm. The source power is adjusted so that the detector receives a similar number of photons in both tests. We find that, despite not generating any significant output signal during the illumination phase, the 750 nm photons cause a large persistence response, as shown in Fig \ref{fig: 750 vs 1300nm}. This response is, in fact, considerably higher than that produced by a comparable amount of 1300 nm photons.

The persistence induced by illumination below the device’s short-wavelength cutoff suggests a contribution associated with the CdTe layer or its interface with the HgCdTe absorber since photons at those wavelengths cannot reach the absorber. The CdTe layer serves as a buffer during growth, providing a better lattice match with the HgCdTe than with the underlying GaAs wafer. Additional testing outside the scope of this paper shows that wavelengths below 750 nm still produce persistence, suggesting potential photoluminescence in the CdTe.

\begin{figure}
\begin{center}
\begin{tabular}{c}
\includegraphics[height=6cm]{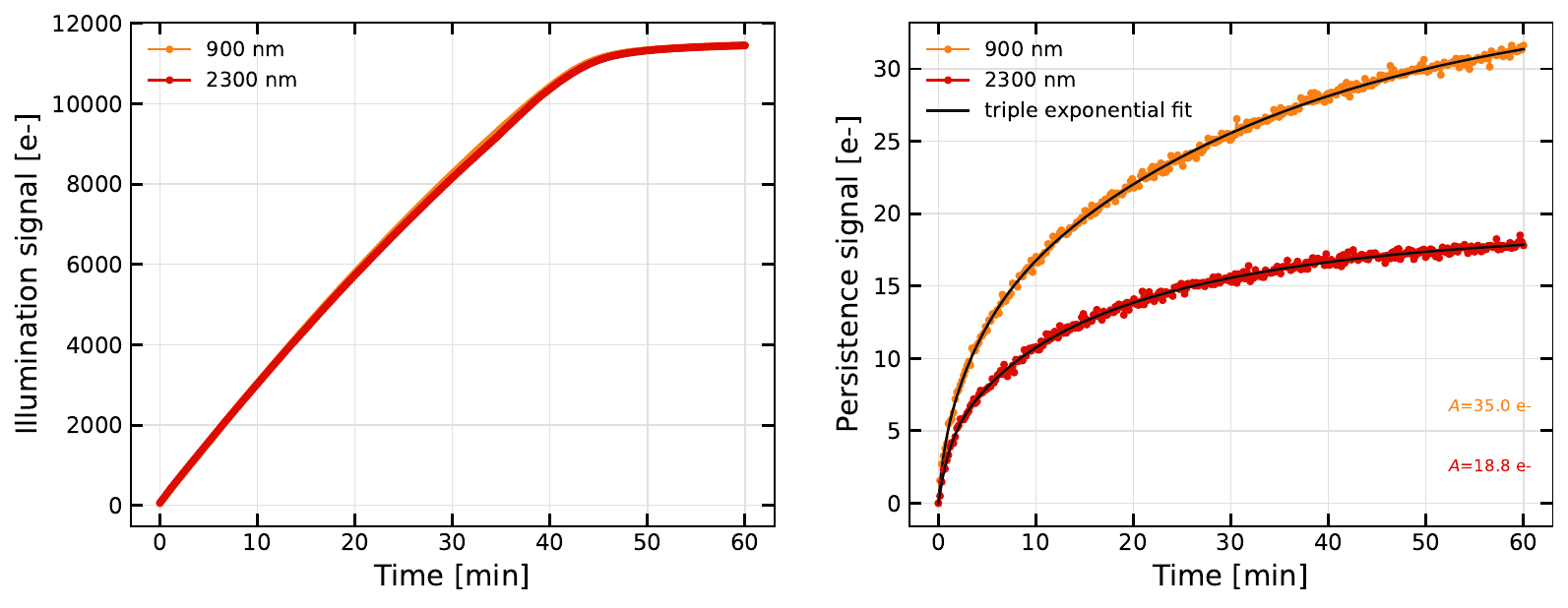}
\end{tabular}
\end{center}
\caption 
{ \label{fig: 900 vs 2300nm}
Illumination and persistence signals at 70 K and 10 V for 900 nm (orange) and 2300 nm (red) illumination, shown as spatial medians within a uniformly illuminated $100 \times 100$ pixel region. \textit{Left}: illumination ramps. \textit{Right}: persistence signal with triple-exponential fits in black. Annotations give the total fitted persistence amplitudes.} 
\end{figure}

We further investigate the wavelength dependence of persistence by conducting a similar test at two wavelengths within the spectral range of the absorber. In this test, we use 900 nm photons, which are preferentially absorbed at the top of the HgCdTe near the CdTe, and 2300 nm photons which travel deeper and are absorbed near the multiplication region. The illumination is set so that both illumination phases produce the same integrated photoelectron signal. The results displayed in Fig.\ref{fig: 900 vs 2300nm} show that the 900 nm stress causes nearly double the persistence of the longer wavelength illumination. A small fraction of the 2300 nm photons is still absorbed near the CdTe/HgCdTe interface, allowing traps in this region to contribute to persistence even at longer wavelengths. The persistence remaining at this wavelength could therefore arise from the same region, from traps elsewhere in the absorber or at passivation interfaces, or from a combination of these contributions.

\subsection{Temperature Dependence}

\begin{figure}
\begin{center}
\begin{tabular}{c}
\includegraphics[height=6.1cm]{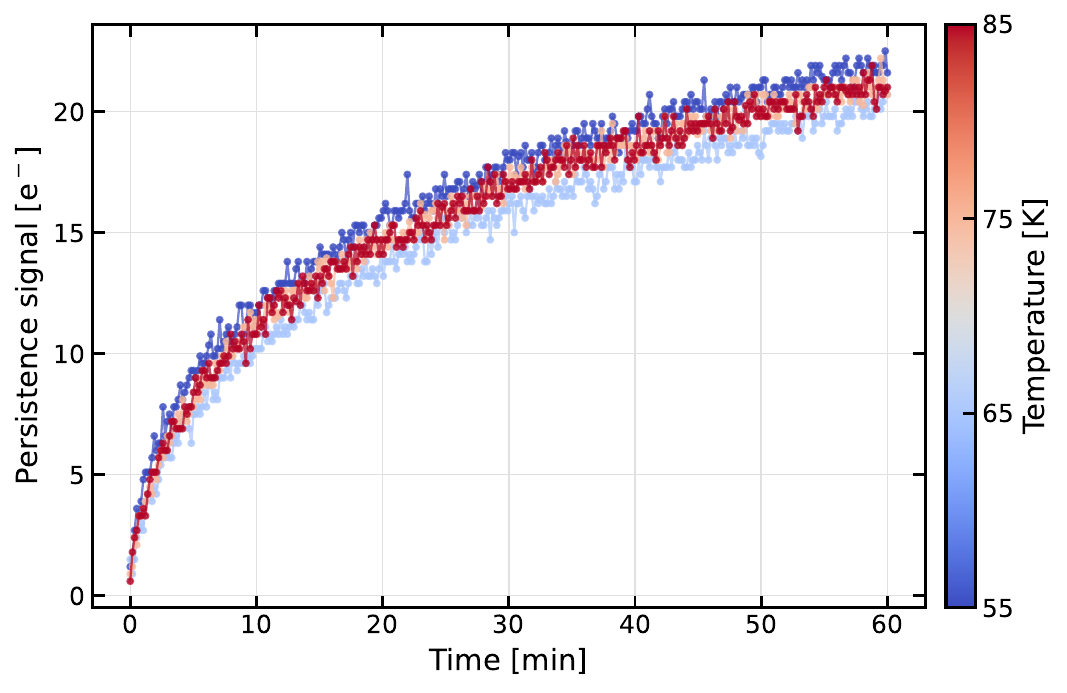}
\end{tabular}
\end{center}
\caption 
{ \label{fig: temperature}
Temperature dependence of persistence at 10 V following the same 1700 nm illumination. Curves show spatial-median persistence signals in the inner-most ring. Colors indicate detector temperature from 55 to 85 K. The persistence signals exhibit similar amplitudes and temporal evolution over this temperature range.} 
\end{figure}

We also investigated the effect of temperature on persistence by conducting tests between 55K and 85K and found no clear changes in either amplitude or timescale, as can be seen in Fig.\ref{fig: temperature}. This observation argues against thermally activated release as the dominant mechanism over the investigated temperature range since increasing temperature would be expected to accelerate electron release and shorten the persistence timescale.

The absence of temperature dependence instead suggests that persistence could be governed by tunneling effects, whereby trapped electrons escape through a potential barrier with little dependence on thermal excitation. Tunneling in LmAPDs preferentially occurs at material interfaces, and although the annealing of CdTe/HgCdTe interfaces is designed to reduce access to surface related traps, trap-assisted tunneling in rare surface defects remains possible. Such a mechanism could account for the absence of temperature dependence, but these measurements alone do not establish the location of the trapping sites.

\subsection{Longer-term Persistence}
\label{sec: long pers}

\begin{figure}
\begin{center}
\begin{tabular}{c}
\includegraphics[height=6.2cm]{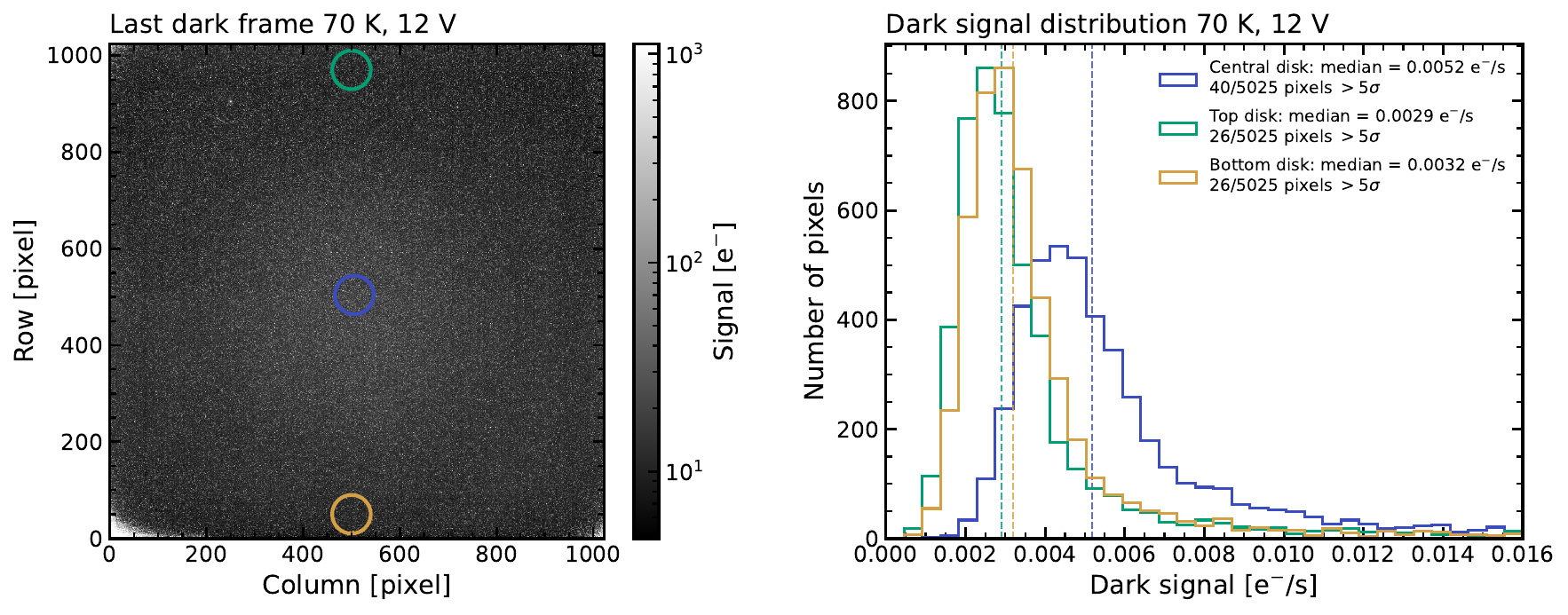}
\end{tabular}
\end{center}
\caption 
{ \label{fig: long}
Dark signal distributions in three detector regions at 70 K and a detector bias of 12 V, at least 12 hours after the preceding illumination. \textit{Left}: final dark frame in electrons from a one hour baseline dark, displayed on a logarithmic color scale. Colored circles mark three 35-pixel-radius regions: the center disk is centered on the illumination centroid, and the top and bottom ones are under the mask, which blocks the illumination. We select two separate regions under the mask, to show that the dark signal does not vary significantly across the array. \textit{Right}: corresponding dark-signal histograms, estimated per pixel from the last-minus-first frame difference divided by the elapsed time. Dashed lines indicate the medians; legend entries also give the number of "hot pixels" exceeding the median by more than $5\sigma$.} 
\end{figure}

Throughout the persistence testing campaign, which extended over several weeks, we observed a gradual increase in the baseline dark signal of a few electrons per hour, with no recovery to its initial level during the intervals between tests. This behavior is apparent in Fig.\ref{fig: 3 steps}: despite an idle period exceeding 12 hours since the preceding test, the baseline dark signals differ between the illuminated rings, with the inner rings, receiving more light during the tests, exhibiting a small excess. This is further illustrated in Fig.\ref{fig: long}, where we observe that the median dark signal in the previously illuminated central region is nearly twice that in the masked regions, which were shielded from illumination throughout testing. This general increase in dark signal also manifests as a longer tail in the pixel distribution, corresponding to more hot pixels. This longer-term component of persistence does not appear in the triple-exponential fitting, which is limited to the duration of individual tests.

Warming the detector to room temperature restores the original baseline dark signal and hot-pixel population, whereas warming to 120~K produces no measurable recovery under the conditions tested. The accumulated excess is therefore reversible, although it cannot be removed by the modest temperature excursion investigated here. Repeated readout and reset cycles at high bias reduced the accumulated excess in some tests, but the effectiveness and reproducibility of this procedure require further investigation.

One possible explanation for this longer-term persistence component is that, at high gain, some electrons may avoid impact ionization and reach very high energy levels due to the strong avalanche field. These electrons could disrupt relatively weak Hg bonds, creating defects that enhance tunneling and produce a lasting increase in dark current. Within this interpretation, warming to room temperature could enable atomic rearrangements that remove these defects and restore performance. This mechanism remains a hypothesis rather than an established explanation for the observed long-term persistence.

Regardless of its provenance, this cumulative excess dark signal may limit prolonged low-background operation, particularly where maintaining low dark-current levels and a small hot-pixel population is essential, and where room-temperature warm-ups are impractical.

\section{Conclusion and Future Efforts}

We characterized image persistence in LmAPD arrays and established the following properties within the range of conditions investigated:

\begin{itemize}
    \item Persistence in LmAPDs is well described by a sum of three decaying exponentials over the one hour measurement interval.
    \item Persistence amplitude increases sublinearly with illumination fluence, following a power law with an exponent of $0.58$. In the tested illumination range, the integrated persistence amplitude remains below one percent of the previous illumination signal.
    \item The decay timescale of persistence shows no dependence on the illumination duration of the previous exposure.
    \item Electrons from persistence undergo avalanche multiplication, meaning that the persistence signal is amplified with detector gain. Consequently, individual charge-release events can be resolved as discrete steps in up-the-ramp data at high gain.
    \item Shorter wavelengths cause more persistence than longer ones, and wavelengths below the 0.8~$\mu m$ cutoff of the device can also cause persistence.
    \item Persistence amplitude and decay timescales show no clear temperature dependence between 55 and 85~K.
    \item A separate longer-term component remains detectable for more than one day. Annealing the device to room temperature restores baseline performance, but warming it up to 120~K produces no substantial improvement. Continuously reading/resetting the array can help reduce longer-term persistence but warrants further investigation.
\end{itemize}

Because the widely used exponential formalism accurately describes persistence in LmAPDs, users can adapt existing methods developed for other HgCdTe arrays to characterize, calibrate, and correct the persistence signal from subsequent exposures. Moreover, the resolution of individual electron-release events reveals the discrete, stochastic processes underlying the ensemble exponential decay. These electrons undergo the same avalanche multiplication as photoelectrons, producing indistinguishable detection events that can contribute false-positives and limit photon-counting sensitivity in low-flux applications.

These results also constrain the underlying mechanisms of persistence and where they manifest within the device. The amplification of persistence and the sub-linear power-law that it follows with illumination level are consistent with a finite trap population upstream of the multiplication region. The independence with temperature is consistent with trap-assisted tunneling as the main underlying mechanism, and the wavelength dependence points to traps within or near the HgCdTe absorber, preferentially at the interface with the CdTe buffer. Longer-term persistence and its recovery upon warming up to room temperature could be explained by Hg bond breaking, which also results in defects and tunneling current in a less reversible fashion.

Future efforts will address this longer-term persistence to better understand its impact on astronomical observations and its physical origins. We also plan to investigate the effects of persistence on prospective photon counting operations.

This work has been a collaboration mainly between the Institute for Astronomy, University of Hawai‘i, Institute for Astronomy, University of California, Berkeley and Leonardo UK, Southampton, UK as part of a long-term effort to make LmAPDs suitable for future astronomical instruments. The detailed characterization of this generation of LmAPDs from Leonardo has highlighted the areas of the LmAPD that need the most improvement. A new generation of devices has been prepared with lower dark current (particularly tunnel current), reduced hot-electron probability, higher QE, better signal uniformity and in particular a completely redesigned CdTe/HgCdTe interface, the main suspected source of persistence revealed in this study. Detailed measurements performed on these future LmAPD generations will be key for driving these devices to higher performance and technology readiness level.

\subsection*{Disclosures}

The authors declare the following competing interests: IB, DO, MH, CM and TR are employees of Leonardo UK, the manufacturer of the array technology that is the subject of this study. Contractual non-disclosure agreements guaranty that all data publication remains solely at the discretion of the academic partners; as such, the company had no role in the underlying study design, data analysis, or oversight regarding the decision to publish.  The remaining authors declare no competing interests.

\subsection* {Code, Data, and Materials Availability} 
Code and data may be obtained upon request. Contact the lead author at ghuber@hawaii.edu .

\subsection* {Acknowledgments}

The authors thank Titouan Le Goff for sharing his expertise in detector persistence and for his valuable advice in designing our testing procedure. The authors also thank Elizabeth George for her helpful feedback on the manuscript. This work was supported by the National Aeronautics and Space Administration (NASA) Strategic Astrophysics Technology (SAT) program under grants 80NSSC20K0330 and 80NSSC25K7007.


\bibliography{report}   
\bibliographystyle{spiejour}   


\vspace{2ex}\noindent\textbf{Guillaume Huber}  is a PhD student in astronomy at the University of Hawai‘i at Mānoa and a visiting student researcher at the University of California, Berkeley. He holds MS degrees in applied physics and optics from Institut d’Optique, Université Paris-Saclay, and in astronomy from the University of Hawai‘i at Mānoa. His research focuses on low-noise infrared detectors, including linear-mode avalanche photodiode arrays, and target selection for the Habitable Worlds Observatory. His broader interests include high contrast imaging, optical design and astronomical instrumentation.
\vspace{1ex}
\noindent Biographies and photographs of the other authors are not available.

\listoffigures

\end{spacing}
\end{document}